\documentclass[11pt,a4paper]{article}
\usepackage[T1]{fontenc}
\usepackage[utf8]{inputenc}
\usepackage{lmodern}
\usepackage{amsmath,amssymb,bm}
\usepackage{graphicx}
\usepackage{geometry}
\usepackage{microtype}
\usepackage{hyperref}
\usepackage{cite}
\usepackage{placeins}
\hypersetup{colorlinks=true,citecolor=blue,linkcolor=blue,urlcolor=blue}
\numberwithin{equation}{section}

\newif\ifshowgeometrydiagram
\showgeometrydiagramfalse  
\newcommand{\draftgraphic}[3]{%
  \IfFileExists{#1}{%
    \includegraphics[width=#3\linewidth]{#1}%
  }{%
    \fbox{\parbox[c][#2][c]{\dimexpr#3\linewidth-2\fboxsep-2\fboxrule\relax}{%
      \centering\small\textbf{Figure placeholder}\\[0.7em]
      \texttt{\detokenize{#1}}\\[0.7em]
      \footnotesize Insert the final artwork using this filename.%
    }}%
  }%
}

\title{Magnetic Islands in an Integrable Reversed-Current Configuration}
\author{Tiago Kroetz\\
\small Universidade Tecnológica Federal do Paraná,\\
\small Pato Branco, PR, Brazil\\
\small \textit{Corresponding e-mail: kroetz@utfpr.edu.br}}
\date{}

\begin{document}
\maketitle

\begin{abstract}
We develop an analytically tractable,
magnetostatic model in cylindrical geometry, beginning with Amp\`ere's law
for an axial current density that changes sign across the cross-section.
The resulting azimuthal magnetic field vanishes on a distinguished circular
surface, where the field-line angular rotation reverses. A superposed uniform transverse magnetic field breaks axisymmetry while preserving translational invariance along the cylinder axis, thereby retaining the integrability of the field-line dynamics. Starting from the magnetic vector potential, we establish a
Hamiltonian description of the field-line coordinates and explicitly obtain
polar canonical variables. The transverse field breaks the degeneracy of the circular
surface of stationary field lines, producing elliptic and hyperbolic
fixed points and a magnetic island bounded by a separatrix.  We obtain the leading square-root scaling of the island width with the transverse field strength and examine the evolution of the phase-space structure, including a saddle--centre bifurcation.
\end{abstract}


\section{Introduction}\label{sec:intro}

In undergraduate electromagnetism, considerable attention is devoted to determining the magnetic fields generated by different current distributions, while the geometry of the corresponding field lines is usually explored only qualitatively \cite{Griffiths}. Hamiltonian mechanics, in turn, provides a language for understanding trajectories, invariant curves, fixed points, and separatrices \cite{Goldstein}. These two perspectives meet in the Hamiltonian description of magnetic field lines, a connection explored in previous theoretical and pedagogical studies \cite{VianaCaldas1991,Viana1993,VianaMugnaineCaldas2023}, but less commonly developed in elementary treatments of electromagnetism. This approach offers an instructive example of how Hamiltonian methods extend beyond the motion of material particles. In this setting, magnetic field lines are regarded as trajectories of a dynamical system, with a spatial coordinate playing the role ordinarily assigned to time. Unlike the motion of charged particles governed by the Lorentz force, these trajectories describe curves tangent to the magnetic field, and their associated Hamiltonian is related to magnetic flux geometry rather than mechanical energy.

Magnetic confinement of plasmas in nuclear-fusion devices provides
an interesting physical motivation for studying magnetic field-line
geometry \cite{Freidberg2007}. In a tokamak, a high-temperature
plasma, consisting of ionized particles, is confined within a
toroidal chamber by magnetic fields that prevent direct contact
with the vessel walls. The combination of a strong toroidal
magnetic field and a poloidal component generated by electric
currents flowing through the plasma produces helically winding
magnetic field lines. Additional external currents can modify
the geometry and topology of magnetic surfaces, including the
formation of separatrices associated with divertor configurations
\cite{Kroetz2013}. Hamiltonian and symplectic approaches, ranging from simplified
integrable models to realistic magnetic configurations, have been employed to investigate magnetic field-line geometry,
magnetic islands, separatrices, and magnetic footprints
\cite{Kroetz2010,Kroetz2012,PunjabiAli2011,Makarov2026}. These applications motivate the study of simplified magnetic configurations whose field-line topology can be investigated analytically.

Here we consider a cylindrical configuration with a prescribed axial current density that reverses sign with radius.
Tokamak experiments have revealed hollow current profiles
and regions of nearly vanishing central current density
\cite{Hawkes2001,Fujita2005}, while equilibrium
reconstructions consistent with experimental measurements
have shown that central current reversal cannot be ruled
out \cite{Rodrigues2007}. Theoretical studies have further
demonstrated the existence of magnetic equilibria with
reversed central currents and investigated their magnetic
topology, including the formation of non-nested magnetic
surfaces \cite{Martynov2003,Wang2004,Rodrigues2005,
Martins2011,Ciro2013}. Related studies have investigated the effects of symmetry
breaking on magnetic field-line topology in reversed-current
configurations \cite{Bartoloni2016}.

In the simplified configuration considered here, Amp\`ere's
law leads to an azimuthal magnetic field that also changes
sign, producing, in the presence of a uniform axial field,
a cylindrical surface where the angular winding of magnetic
field lines vanishes. The introduction of a uniform
transverse magnetic field breaks the axial symmetry and
removes this degeneracy, giving rise to elliptic and
hyperbolic fixed points and an associated separatrix. We develop the
Hamiltonian description from the vector potential and
a canonical transformation, showing how these geometrical
structures emerge from a simple electromagnetic
configuration. We also examine how increasing the transverse
field strength leads to a collision of fixed points.
Despite its nontrivial phase-space topology, the field-line
dynamics remains integrable. 

From an educational perspective, the present model
provides a direct connection between topics commonly
treated separately in undergraduate physics courses.
Starting from Ampère's law, students can follow the
construction of a magnetic field-line Hamiltonian
and use it to investigate fixed points, invariant
curves, separatrices, and bifurcations.
Unlike more elaborate magnetic configurations,
the simple superposition of magnetic fields allows
these structures to be explored analytically
without requiring knowledge of plasma equilibrium
theory or advanced mathematical methods and
special functions.
Furthermore, the transverse field introduces a
single control parameter through which the
splitting of a degenerate circle of stationary
field lines into isolated fixed points and
the subsequent saddle--centre bifurcation
can be examined.
These features make the model suitable for
advanced undergraduate and introductory
graduate courses in electromagnetism and
analytical mechanics.

The paper is organized as follows. In Sec. 2,
we introduce the reversed-current distribution
and derive the corresponding magnetic field,
including the effect of a uniform transverse
component and the stability of the resulting
fixed points. In Sec. 3, we obtain the Hamiltonian
formulation from the magnetic vector potential
and introduce suitable canonical coordinates.
Section 4 examines the growth of the magnetic
island, derives an analytical estimate of its
width, and investigates the saddle--centre
bifurcation. Section 5 discusses the pedagogical
relevance of the model and its contributions
to the teaching of electromagnetism and
Hamiltonian mechanics. Finally, Sec. 6
summarizes the main results and conclusions.

\section{Magnetic field configuration}\label{sec:field}

\subsection{A cylindrical current distribution}\label{subsec:equilibrium}

\begin{figure}[htbp]
\centering
\includegraphics[width=0.7\textwidth]{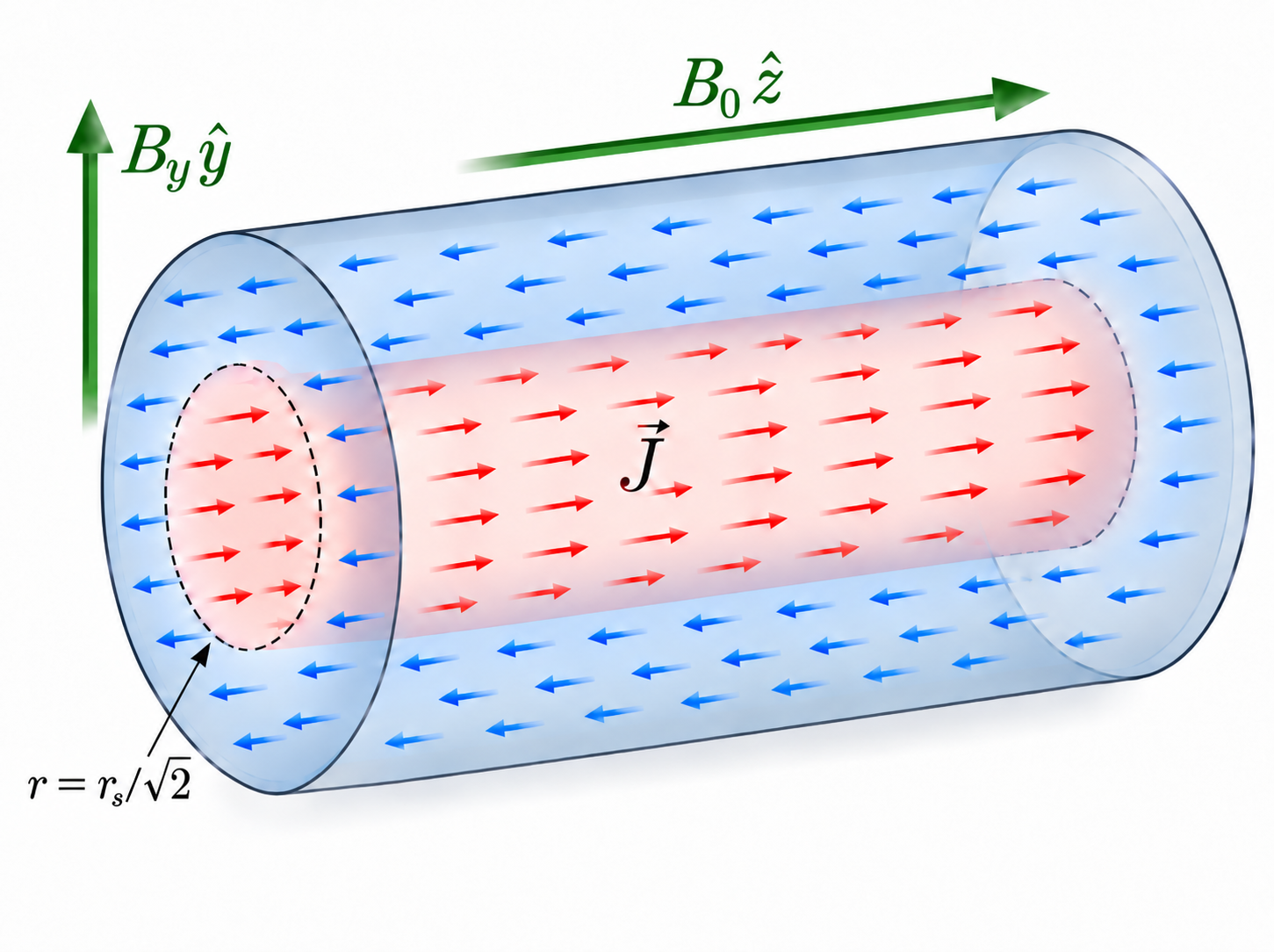}
\caption{Schematic representation of the cylindrical
magnetic configuration. The axial current density
$\mathbf{J}$ reverses direction across the cylindrical
surface $r=r_s/\sqrt{2}$, indicated by the dashed
line.}
\label{fig:schematic}
\end{figure}

We consider a magnetostatic configuration consisting of a
straight cylinder described by cylindrical coordinates
$(r,\theta,z)$, as schematically illustrated in
Fig.~\ref{fig:schematic}. The model is inspired by the
magnetic configuration of a tokamak and can be viewed as
a zeroth-order, large-aspect-ratio approximation to a
toroidal plasma with a circular cross-section. In this
approximation, the toroidal direction is represented by
the straight axial coordinate $z$, along which a uniform
magnetic field $\bm B_0=B_0\hat{\bm z}$ is imposed.
An electric current density $\bm J(r)$ flows parallel
to the cylinder axis, with opposite directions in the
inner and outer radial regions, as indicated by the
arrows in Fig.~\ref{fig:schematic}. This current
distribution generates an azimuthal magnetic field
$B_\theta(r)$, whose radial dependence will be
determined from Amp\`ere's law. The figure also
illustrates a uniform transverse magnetic field
$\bm B_y=B_y\hat{\bm y}$, which will be introduced
in Sec.~\ref{subsec:asymmetry} to break the axial
symmetry of the configuration. The model neglects
toroidal curvature and associated geometrical
corrections, and the magnetic field is prescribed
without solving the Grad--Shafranov equation.

For a transparent analytic example we prescribe
\begin{equation}\label{eq:J}
\bm J(r)=J_0\left(2\frac{r^2}{r_s^2}-1\right)\hat{\bm z},
\qquad J_0>0.
\end{equation}
This quadratic form is regarded as a local expansion in the central
region of the reference cylinder. At larger radii, omitted higher even
powers of $r$ would modify the profile, allowing the current density to
attain a maximum and eventually decrease towards the plasma edge. Those
terms are deliberately excluded from the present analytically solvable
model; equation~\eqref{eq:J} should not be extrapolated to arbitrarily
large $r$.

For an axisymmetric field $\bm B=B_\theta(r)\hat{\bm\theta}+B_0\hat{\bm z}$,
Amp\`ere's law yields
\begin{align}
2\pi r B_\theta(r)&=\mu_0 I_{\mathrm{enc}}(r),\\
I_{\mathrm{enc}}(r)&=2\pi\int_0^r J_z(r')r'\,\mathrm dr'
=\pi J_0r^2\left(\frac{r^2}{r_s^2}-1\right).
\end{align}
Consequently,
\begin{equation}\label{eq:Btheta}
B_\theta(r)=\frac{\mu_0J_0r}{2}\left(\frac{r^2}{r_s^2}-1\right).
\end{equation}
The \emph{local} current density changes sign at
$r_s/\sqrt{2}$, whereas the \emph{enclosed} current and
$B_\theta$ vanish at $r=r_s$. 

Magnetic field lines are curves whose tangent vectors
are everywhere parallel to the local magnetic field.
This geometrical condition can be expressed as
\begin{equation}
    \mathrm{d}\bm{\ell}\times\bm{B}=\bm{0},
    \label{eq:field_line_condition}
\end{equation}
where $\mathrm{d}\bm{\ell}$ is an infinitesimal
displacement along a field line. In cylindrical
coordinates, this displacement is written as
$\mathrm{d}\bm{\ell}
=\mathrm{d}r\,\hat{\bm r}
+r\,\mathrm{d}\theta\,\hat{\bm\theta}
+\mathrm{d}z\,\hat{\bm z}$.
Substituting this expression into
Eq.~\eqref{eq:field_line_condition} and considering
a magnetic field with components
$(B_r,B_\theta,B_z)$, we obtain
\begin{equation}
    \frac{\mathrm{d}r}{\mathrm{d}z}
    =\frac{B_r}{B_z},
    \label{eq:field_line_radial}
\end{equation}
and
\begin{equation}
    \frac{\mathrm{d}\theta}{\mathrm{d}z}
    =\frac{B_\theta}{rB_z}.
    \label{eq:field_line_angular}
\end{equation}
These equations describe the radial and angular
coordinates of a magnetic field line as functions
of the axial coordinate $z$, which serves as a
spatial evolution parameter provided that
$B_z\neq 0$.

For the axisymmetric magnetic configuration
considered here, $B_r=0$ and $B_z=B_0$.
Substituting these components and the azimuthal
field obtained from Amp\`ere's law into
Eqs.~\eqref{eq:field_line_radial} and
\eqref{eq:field_line_angular}, we find
\begin{equation}
    \frac{\mathrm{d}r}{\mathrm{d}z}=0,
    \label{eq:axis_radial}
\end{equation}
and
\begin{equation}
    \frac{\mathrm{d}\theta}{\mathrm{d}z}
    =\omega_0\left(\frac{r^2}{r_s^2}-1\right),
    \label{eq:axis-lines}
\end{equation}
where $\omega_0=\mu_0J_0/(2B_0)$ is a
characteristic spatial angular frequency.

Equation~\eqref{eq:axis_radial} shows that each
field line remains at a constant radial distance
from the cylinder axis. The quantity
$\omega(r)=\mathrm{d}\theta/\mathrm{d}z$
represents the angular winding rate of a field
line around this axis as the axial coordinate
increases. Unlike an ordinary angular frequency,
which measures angular displacement per unit
time, $\omega(r)$ measures angular displacement
per unit length. Its magnitude determines how
tightly a field line winds around the cylinder,
while its sign specifies the direction of winding.
In particular, $\omega(r)<0$ for $r<r_s$ and
$\omega(r)>0$ for $r>r_s$, corresponding to
opposite winding directions. At $r=r_s$,
the angular winding rate vanishes, and the
corresponding field lines become straight and
parallel to the cylinder axis. 
In the large-aspect-ratio tokamak approximation,
the angular winding rate $\omega(r)$ is proportional
to the inverse of the magnetic safety factor $q(r)$.
The latter can be interpreted as the number of
toroidal turns per poloidal turn of a magnetic
field line.

\begin{figure}[htbp]
\centering
\includegraphics[width=0.7\textwidth]{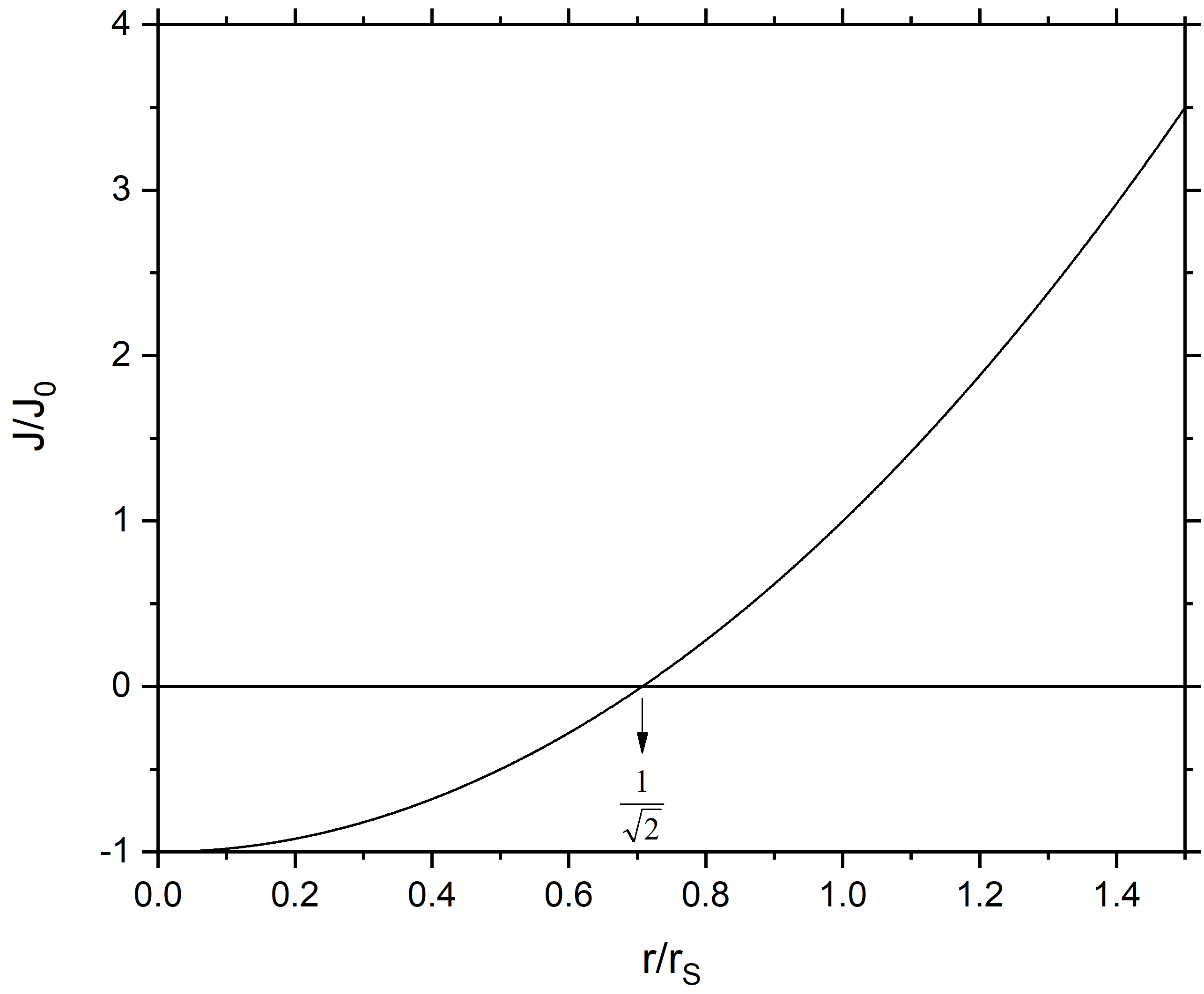}
\caption{Normalized axial current density as a
function of $r/r_s$. The current is negative near the axis and crosses
zero at $r/r_s=1/\sqrt{2}$. The quadratic approximation is intended
for the central region and is not extrapolated to the plasma edge.}
\label{fig:current}
\end{figure}

\begin{figure}[htbp]
\centering
\includegraphics[width=0.7\textwidth]{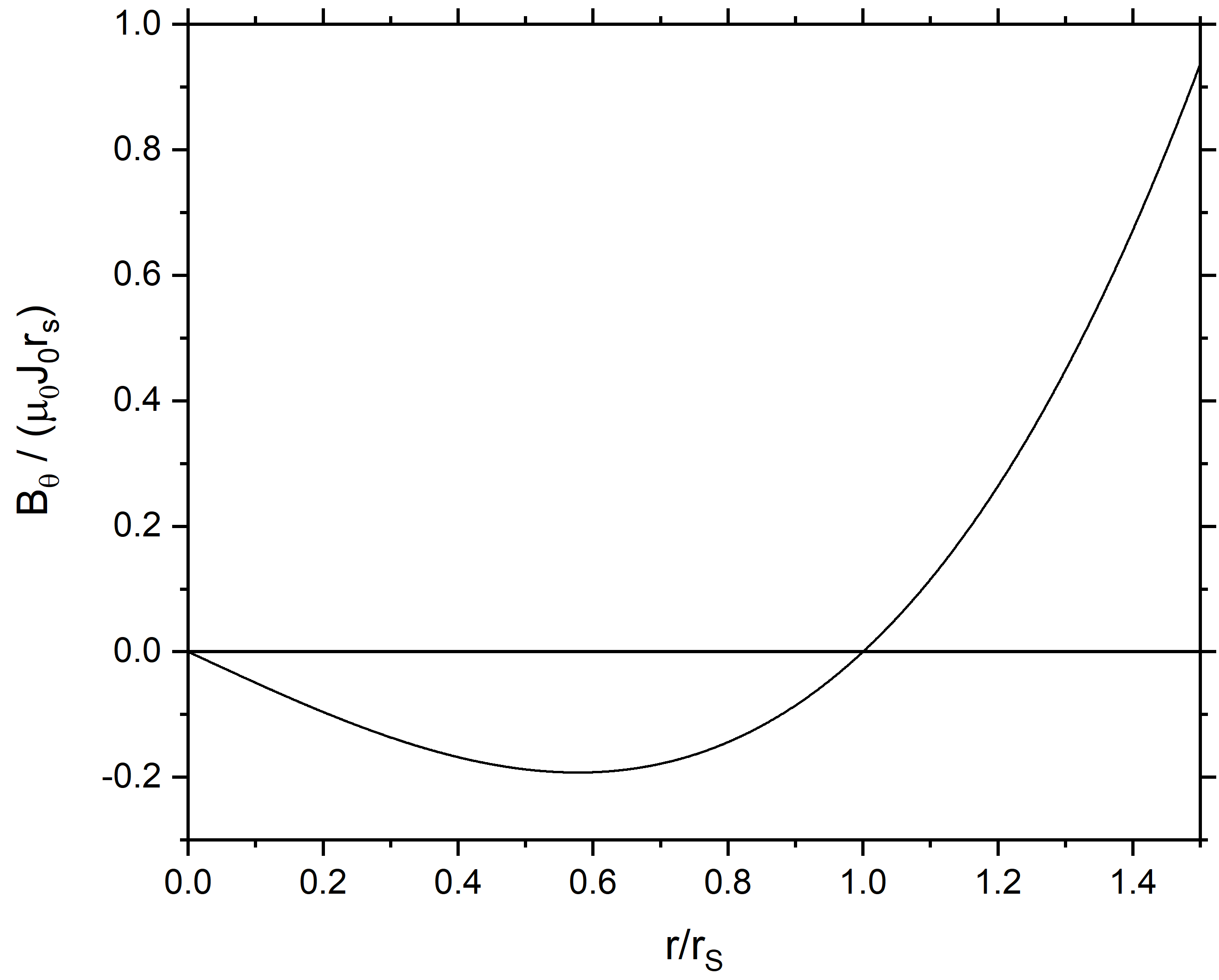}
\caption{Normalized azimuthal field
as a function of $r/r_s$.
The field changes sign at $r=r_s$, where the total enclosed axial
current vanishes.}
\label{fig:btheta}
\end{figure}

\begin{figure}[htbp]
\centering
\includegraphics[width=0.7\textwidth]{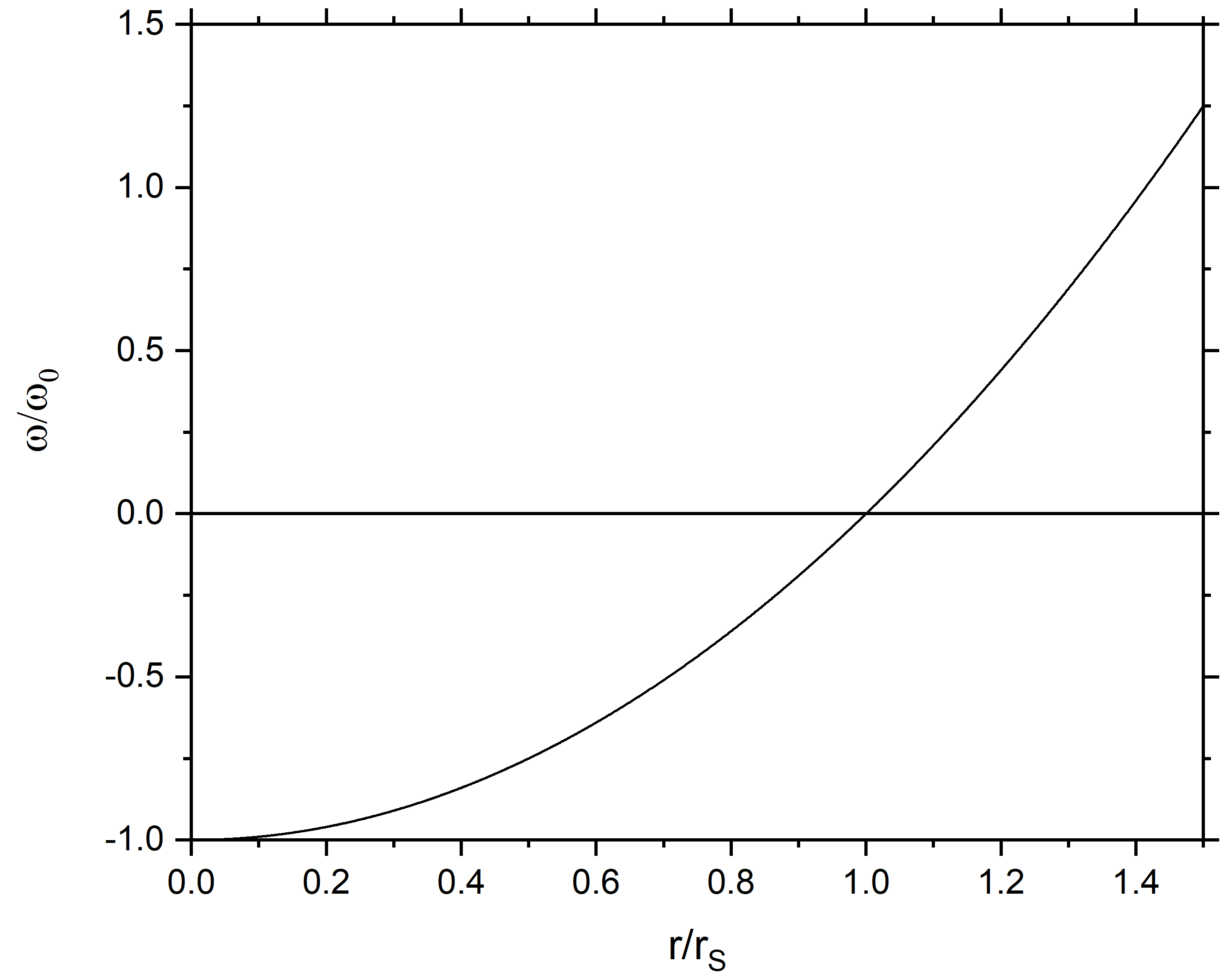}
\caption{Normalized spatial rotation frequency as a function of $r/r_s$.
Its sign indicates the direction of winding of a magnetic field line
as the axial coordinate $z$ increases. At $r=r_s$ the line has no
transverse rotation and is parallel to the cylinder axis.}
\label{fig:omega}
\end{figure}

Figures~\ref{fig:current}, \ref{fig:btheta} and
\ref{fig:omega} show the normalized radial profiles of the current density, the azimuthal magnetic field, and the angular winding rate, respectively. The current density increases quadratically with radius and reverses sign at $r=r_s/\sqrt{2}$. In contrast, the azimuthal magnetic field vanishes at the cylinder axis, reaches a negative minimum, and changes sign only at $r=r_s$. This distinction arises because $B_\theta(r)$ depends on the total current enclosed within a circular path of radius $r$, rather than on the local current density. The angular winding rate $\omega(r)$ also changes sign at $r=r_s$, indicating a reversal in the winding direction of the magnetic field lines. At this radius, the azimuthal component vanishes and the field lines become straight, parallel to the cylinder axis.

\begin{figure}[htbp]
\centering
\includegraphics[width=0.7\textwidth]{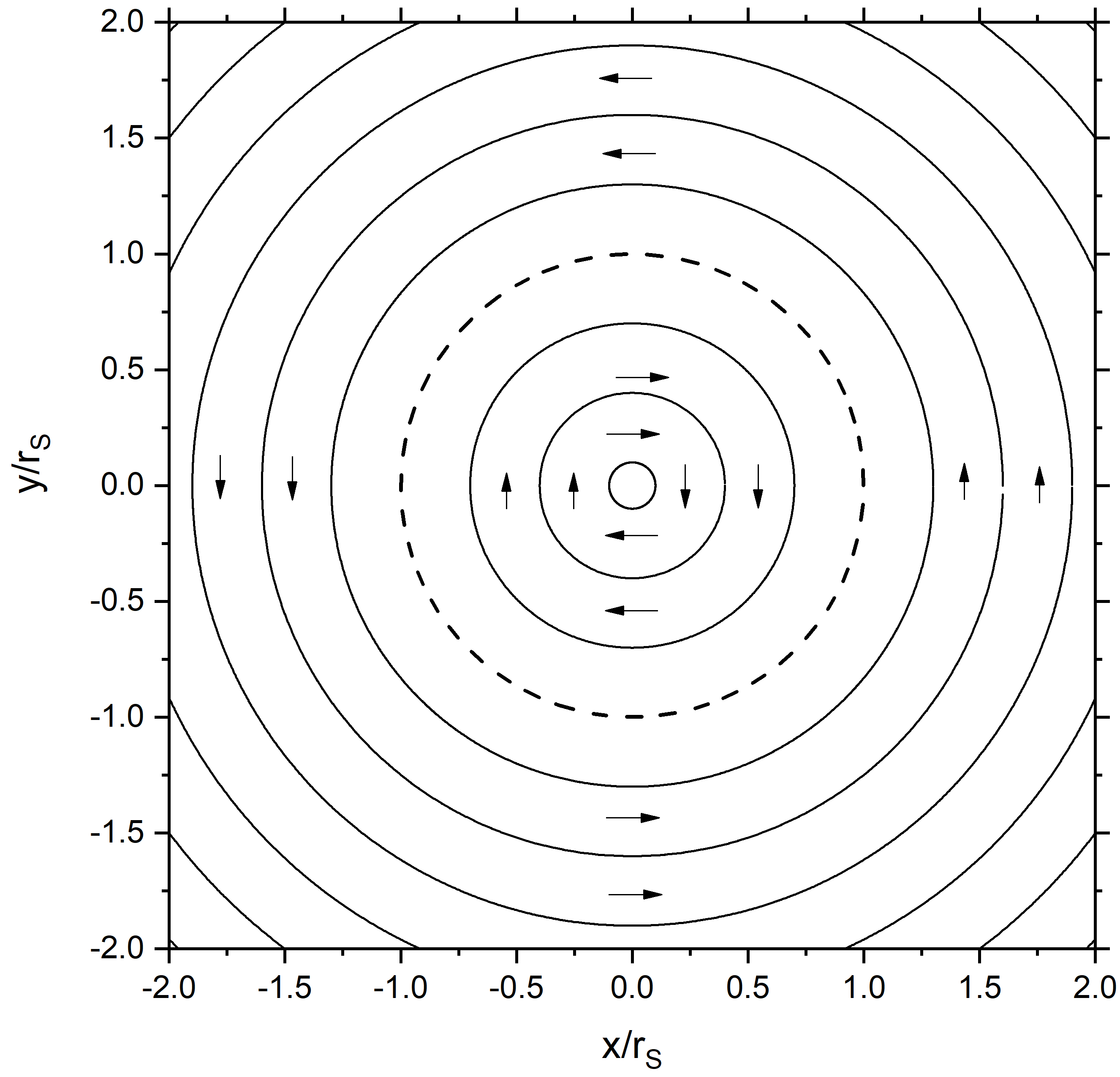}
\caption{Cross sections of the cylindrical magnetic
surfaces in the axisymmetric configuration. The dashed
circle marks $r=r_s$, where $\omega=0$, while the arrows
indicate clockwise winding inside and counterclockwise
winding outside this surface as $z$ increases.}
\label{fig:axis_surfaces}
\end{figure}

In the axisymmetric configuration, magnetic field lines
lie on concentric cylindrical surfaces, whose cross
sections are represented by circles in the transverse
plane, as shown in Fig.~\ref{fig:axis_surfaces}.
Each circular trajectory corresponds to the transverse
projection of a helical field line, with the arrows
indicating its winding direction as the axial coordinate
$z$ increases. Within the dashed circle ($r<r_s$),
the winding is clockwise ($\omega<0$), whereas outside
it ($r>r_s$), the winding is counterclockwise
($\omega>0$). The dashed circle marks the cylindrical
surface $r=r_s$, where the azimuthal magnetic field
and the angular winding rate vanish. Unlike the other
circles, it does not represent the transverse trajectory
of a single field line, but rather a continuous family
of stationary points corresponding to straight magnetic
field lines parallel to the cylinder axis. Although
this surface separates regions with opposite winding
directions, it is not a Hamiltonian separatrix.
As we shall see, the introduction of a transverse
magnetic field breaks this degeneracy, giving rise to
isolated elliptic and hyperbolic fixed points and
an associated separatrix.

\subsection{A simple departure from cylindrical symmetry}\label{subsec:asymmetry}

We now consider the simplest possible departure from the
cylindrical symmetry of the preceding configuration by
introducing a uniform magnetic field perpendicular to
the cylinder axis. Such a field may be regarded as a
local approximation to the circular magnetic field
generated by a distant straight conductor parallel to
the cylinder. If the conductor is sufficiently far away,
the curvature and spatial variation of its magnetic
field can be neglected within the region of interest.
Choosing the transverse field along the $y$ direction,
as illustrated in Fig.~\ref{fig:schematic}, we write

\begin{equation}
    \bm B_y=B_y\hat{\bm y},
    \label{eq:transverse_field}
\end{equation}

where $B_y>0$ is constant. Using
$\hat{\bm y}=\sin\theta\,\hat{\bm r}
+\cos\theta\,\hat{\bm\theta}$, the total magnetic
field becomes

\begin{equation}
\begin{split}
    \bm B(r,\theta)={}&
    B_y\sin\theta\,\hat{\bm r}  +\left[B_\theta(r)+B_y\cos\theta\right]
    \hat{\bm\theta}
    +B_0\hat{\bm z}.
\end{split}
\label{eq:Btotal}
\end{equation}

The resulting field continues to satisfy Maxwell's
magnetostatic equations, $\bm\nabla\cdot\bm B=0$
and $\bm\nabla\times\bm B=\mu_0\bm J$. Indeed,
the uniform transverse field has zero divergence
and curl, so its addition does not modify the
prescribed axial current density.

Substituting the components of Eq.~\eqref{eq:Btotal}
into the general field-line equations, we obtain

\begin{equation}
    \frac{\mathrm{d}r}{\mathrm{d}z}
    =\frac{B_y}{B_0}\sin\theta,
    \label{eq:asymmetric_radial}
\end{equation}

and

\begin{equation}
    \frac{\mathrm{d}\theta}{\mathrm{d}z}
    =\omega_0\left(\frac{r^2}{r_s^2}-1\right)
    +\frac{B_y}{rB_0}\cos\theta.
    \label{eq:asymmetric_angular}
\end{equation}

Unlike the axisymmetric case, the radial coordinate
is no longer constant along a field line, and the
magnetic surfaces are no longer necessarily circular.
Nevertheless, the magnetic field remains independent
of $z$. As will be demonstrated in the next section,
the field-line equations therefore admit an
autonomous Hamiltonian formulation with one degree
of freedom, preserving the integrability of the system
despite the loss of cylindrical symmetry.

To reduce the number of independent parameters and
simplify the subsequent analysis, we introduce the
dimensionless coordinates $\rho=r/r_s$ and
$\zeta=\omega_0 z$, together with the dimensionless
parameter
$\epsilon=B_y/(B_0\omega_0r_s)
=2B_y/(\mu_0J_0r_s)$.
This rescaling does not restrict the generality
of the model, since particular physical configurations
can be recovered by specifying the corresponding
dimensional scales and field strengths. The field-line
equations then reduce to

\begin{equation}
    \frac{\mathrm{d}\rho}{\mathrm{d}\zeta}
    =\epsilon\sin\theta,
    \label{eq:rhoODE}
\end{equation}

and

\begin{equation}
    \frac{\mathrm{d}\theta}{\mathrm{d}\zeta}
    =\rho^2-1+\frac{\epsilon}{\rho}\cos\theta.
    \label{eq:thetaODE}
\end{equation}

We now investigate the fixed points of this system,
which correspond to straight magnetic field lines
parallel to the cylinder axis. They are obtained
by imposing $\mathrm{d}\rho/\mathrm{d}\zeta=0$
and $\mathrm{d}\theta/\mathrm{d}\zeta=0$.
For $\epsilon>0$ and $\rho>0$, the first condition
requires $\sin\theta=0$, yielding either $\theta=0$
or $\theta=\pi$. Substitution into
Eq.~\eqref{eq:thetaODE} leads to

\begin{align}
\theta=0:&\qquad \rho^3-\rho+\epsilon=0,
\label{eq:cubic0}\\
\theta=\pi:&\qquad \rho^3-\rho-\epsilon=0.
\label{eq:cubicpi}
\end{align}

Of particular interest are the two fixed points
located near the former degenerate surface
$\rho=1$, denoted by the subscripts $H$ and $E$
in anticipation of their hyperbolic and elliptic
character, respectively. For a weak transverse field
($\epsilon\ll1$), their radial coordinates
can be approximated by

\begin{equation}
    \rho_H\simeq1-\frac{\epsilon}{2}+O(\epsilon^2),
    \qquad \theta_H=0,
    \label{eq:rhoH}
\end{equation}

and

\begin{equation}
    \rho_E\simeq1+\frac{\epsilon}{2}+O(\epsilon^2),
    \qquad \theta_E=\pi.
    \label{eq:rhoE}
\end{equation}

To determine their stability, we linearize the
equations around each fixed point. For a general
two-dimensional dynamical system defined by
$\mathrm{d}\rho/\mathrm{d}\zeta=F(\rho,\theta)$
and $\mathrm{d}\theta/\mathrm{d}\zeta=G(\rho,\theta)$,
the Jacobian matrix is

\begin{equation}
    \mathsf{J}=
    \begin{pmatrix}
        \dfrac{\partial F}{\partial\rho}
        &
        \dfrac{\partial F}{\partial\theta}
        \\[6pt]
        \dfrac{\partial G}{\partial\rho}
        &
        \dfrac{\partial G}{\partial\theta}
    \end{pmatrix}.
    \label{eq:Jacobian_general}
\end{equation}

For Eqs.~\eqref{eq:rhoODE} and
\eqref{eq:thetaODE}, we obtain

\begin{equation}
    \mathsf{J}(\rho,\theta)=
    \begin{pmatrix}
        0
        &
        \epsilon\cos\theta
        \\[6pt]
        2\rho-\dfrac{\epsilon}{\rho^2}\cos\theta
        &
        -\dfrac{\epsilon}{\rho}\sin\theta
    \end{pmatrix}.
    \label{eq:Jacobian}
\end{equation}

Evaluating this matrix at
$(\rho_E,\theta_E)=(\rho_E,\pi)$,
its eigenvalues are

\begin{equation}
    \lambda_E^\pm=
    \pm i\sqrt{
        \epsilon\left(
        2\rho_E+\frac{\epsilon}{\rho_E^2}
        \right)
    }.
    \label{eq:eigenE}
\end{equation}

Since $\lambda_E^2<0$, the eigenvalues are
purely imaginary, and the fixed point is
elliptic. Nearby magnetic field lines form
closed trajectories around this point
in the transverse plane.

For $(\rho_H,\theta_H)=(\rho_H,0)$,
the eigenvalues are

\begin{equation}
    \lambda_H^\pm=
    \pm\sqrt{
        \epsilon\left(
        2\rho_H-\frac{\epsilon}{\rho_H^2}
        \right)
    }.
    \label{eq:eigenH}
\end{equation}

Using the fixed-point condition
$\epsilon=\rho_H(1-\rho_H^2)$, we find

\begin{equation}
    \lambda_H^2=
    (1-\rho_H^2)(3\rho_H^2-1)>0,
    \label{eq:eigenH2}
\end{equation}

for the branch $1/\sqrt{3}<\rho_H<1$.
The eigenvalues are therefore real and
of opposite signs, characterizing a
hyperbolic fixed point.

Equation~\eqref{eq:cubic0} also admits a
second positive root for sufficiently small
$\epsilon$, corresponding to an additional
fixed point at $\theta=0$. Its radial
coordinate is approximately

\begin{equation}
    \rho_{\mathrm{in}}\simeq\epsilon,
    \label{eq:rhoin}
\end{equation}

and its eigenvalues are

\begin{equation}
    \lambda_{\mathrm{in}}^\pm=
    \pm i\sqrt{
        \epsilon\left(
        \frac{\epsilon}{\rho_{\mathrm{in}}^2}
        -2\rho_{\mathrm{in}}
        \right)
    }.
    \label{eq:eigenin}
\end{equation}

For the inner branch
$0<\rho_{\mathrm{in}}<1/\sqrt{3}$,
we have $\lambda_{\mathrm{in}}^2<0$,
so this third fixed point is also elliptic.
It lies close to the cylinder axis and
is surrounded by a family of closed
magnetic surfaces. Its collision with
the hyperbolic fixed point as $\epsilon$
increases will be examined later.

\begin{figure}[htbp]
    \centering
   \includegraphics[width=0.7\textwidth]{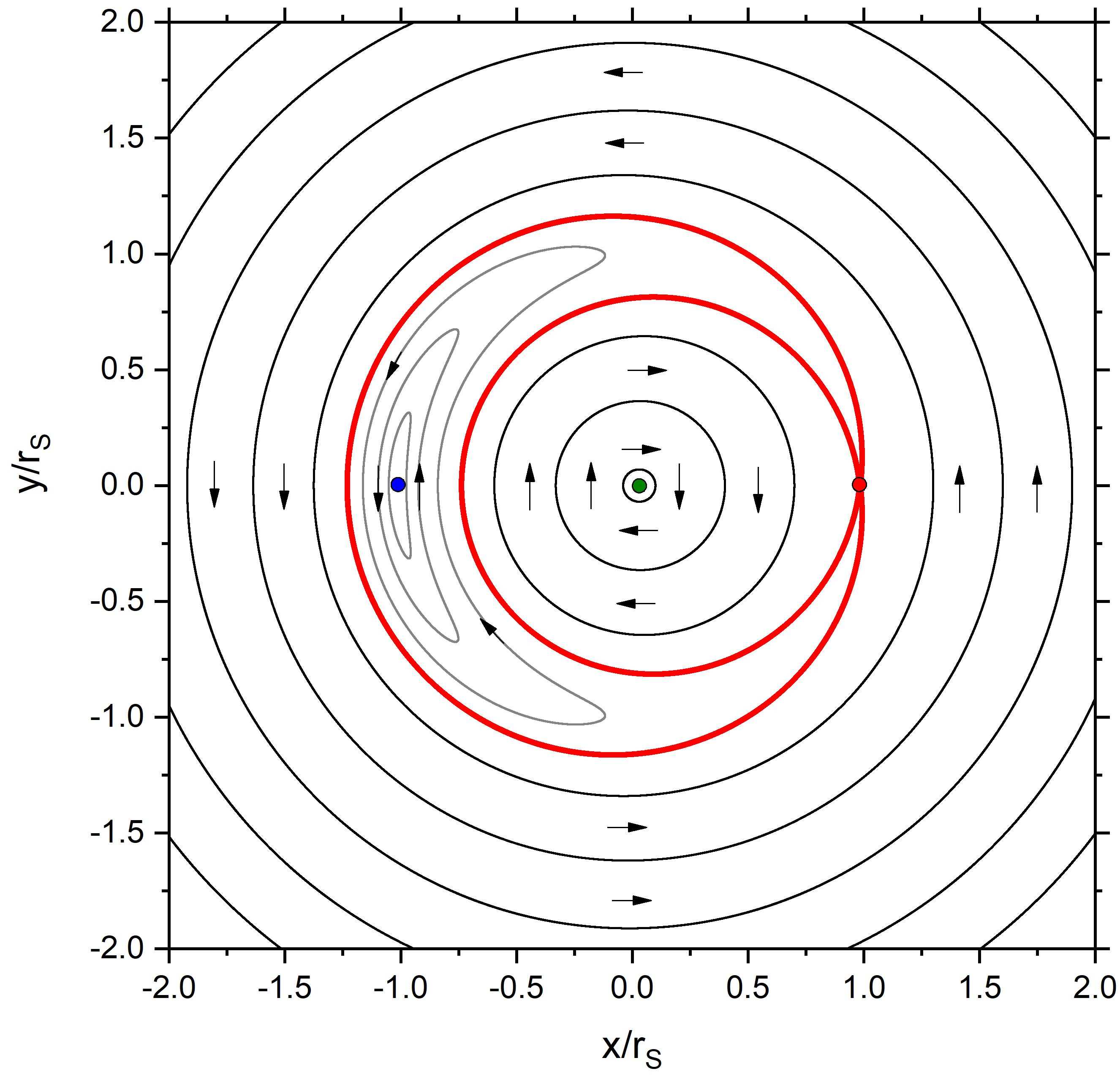}
    \caption{Transverse magnetic surfaces for $\epsilon=0.03$.
The blue (left), red (right), and green (central)
dots indicate the outer elliptic, hyperbolic, and
inner elliptic fixed points, respectively.
The thicker red curves (color online) represent
the separatrix, while gray curves highlight the
magnetic island. Arrows indicate the sense of
field-line circulation along the magnetic surfaces
as $z$ increases.}
    \label{fig:asymmetric}
\end{figure}

The emergence of isolated elliptic and
hyperbolic fixed points produces a
fundamental change in the magnetic topology.
In particular, the hyperbolic point gives
rise to a separatrix that divides distinct
families of magnetic surfaces. This structure
is illustrated in Fig.~\ref{fig:asymmetric},
which shows the transverse magnetic surfaces
in Cartesian coordinates $(x/r_s,y/r_s)$ for $\epsilon=0.03$. Magnetic surfaces were obtained by
numerically integrating Eqs.~\eqref{eq:rhoODE} and
\eqref{eq:thetaODE} using a fourth-order Runge--Kutta
method with step size $\Delta\zeta=10^{-3}$.
Different initial conditions were selected to
illustrate the distinct families of magnetic surfaces. The thicker red curves (color online)
approximate the separatrix and were obtained
by integrating trajectories initialized close
to the hyperbolic fixed point.

The elliptic fixed point at $\rho_E\simeq 1+\epsilon/2$ is
indicated by a blue dot (the leftmost marked
point in the printed version), while the
hyperbolic point at $\rho_H\simeq 1-\epsilon/2$ is indicated by a red dot
(the rightmost marked point). The third,
inner elliptic point at $\rho_{in}\simeq \epsilon$ is marked in green
(the central marked point in the printed
version). In physical space, these fixed points correspond to
straight magnetic field lines parallel to the cylinder
axis, since their transverse coordinates remain constant
as $\zeta$ increases. The gray curves represent
magnetic surfaces within the island bounded
by the separatrix, while the remaining
curves illustrate the magnetic surfaces around
the inner elliptic point and outside the
separatrix. The arrows indicate the sense of circulation of
the field-line projections along the magnetic
surfaces as the axial coordinate $z$ increases. Despite the formation of a separatrix, the field-line
dynamics remains integrable, since the system is
autonomous and has only one Hamiltonian degree of freedom.

\section{From the vector potential to Hamilton's equations}
\label{sec:hamiltonian}

The magnetic field-line equations derived in the previous
section describe the geometry of magnetic surfaces directly
from the electromagnetic field. We now show that the same
dynamics admits a Hamiltonian formulation, establishing
a connection between the magnetic vector potential and
the phase-space structure of an integrable system.

In magnetostatics, the magnetic field can be expressed
in terms of a vector potential through
$\bm B=\bm\nabla\times\bm A$. For the present configuration,
a convenient choice is

\begin{equation}
    \bm A=
    \frac{B_0r}{2}\hat{\bm\theta}
    +A_z(r,\theta)\hat{\bm z}.
    \label{eq:vector_potential}
\end{equation}

The azimuthal component of $\bm A$ reproduces the
uniform axial field $B_0$, while its axial component
determines the transverse magnetic field through

\begin{equation}
    B_r=\frac{1}{r}
    \frac{\partial A_z}{\partial\theta},
    \label{eq:BrAz}
\end{equation}

and

\begin{equation}
    B_\theta=-\frac{\partial A_z}{\partial r}.
    \label{eq:BthetaAz}
\end{equation}

Using the magnetic field components obtained in
Sec.~2, these relations are satisfied by 

\begin{equation}
    A_z(r,\theta)=
    \frac{\mu_0J_0r^2}{4}
    \left(1-\frac{r^2}{2r_s^2}\right)
    -B_yr\cos\theta,
    \label{eq:Az}
\end{equation}

where an arbitrary additive constant has been
set to zero.

The axial component of the vector potential is
directly related to the poloidal magnetic flux
through a radial strip of axial length $L$.
Choosing $A_z(0,\theta)=0$, this flux is given
by $\Phi_p(r,\theta)=-L A_z(r,\theta)$, where
the sign depends on the chosen surface orientation.

Using the dimensionless variables introduced in Sec.~2,
the axial component of the vector potential can be
rewritten as

\begin{equation}
    A_z(\rho,\theta)=B_0\omega_0r_s^2
    \left(
    \frac{\rho^2}{2}-\frac{\rho^4}{4}
    -\epsilon\rho\cos\theta
    \right).
    \label{eq:Az_dimensionless}
\end{equation}

We may then introduce the normalized vector potential
$\mathcal{A}(\rho,\theta)=A_z/(B_0\omega_0r_s^2)$, which
depends only on the dimensionless coordinates and
the parameter $\epsilon$.

Substituting the relations between the magnetic field
components and the vector potential into the field-line
equations, we obtain

\begin{equation}
    \frac{\mathrm{d}\rho}{\mathrm{d}\zeta}
    =\frac{1}{\rho}
    \frac{\partial \mathcal{A}}{\partial\theta},
    \label{eq:rhoAz}
\end{equation}

and

\begin{equation}
    \frac{\mathrm{d}\theta}{\mathrm{d}\zeta}
    =-\frac{1}{\rho}
    \frac{\partial \mathcal{A}}{\partial\rho}.
    \label{eq:thetaAz}
\end{equation}

Although these equations express the field-line
dynamics in terms of derivatives of a single
scalar function, they do not have the canonical
Hamiltonian form. To overcome this difficulty,
we introduce the new radial variable $P=\rho^2$.
Using $\mathrm{d}P/\mathrm{d}\zeta=
2\rho\,\mathrm{d}\rho/\mathrm{d}\zeta$ and
$\partial/\partial P=(1/2\rho)\partial/\partial\rho$,
the field-line equations become
$\mathrm{d}P/\mathrm{d}\zeta=2\partial \mathcal{A}/\partial\theta$
and
$\mathrm{d}\theta/\mathrm{d}\zeta=-2\partial \mathcal{A}/\partial P$.

These relations can be written in canonical form
by defining the dimensionless Hamiltonian

\begin{equation}
    H(P,\theta)=-2\mathcal{A}(P,\theta)+\frac{1}{2},
    \label{eq:H_from_a}
\end{equation}

where the additive constant is chosen so that
the unperturbed Hamiltonian vanishes at the
degenerate surface $P=1$. The field-line equations then
take the standard Hamiltonian form

\begin{equation}
    \frac{\mathrm{d}P}{\mathrm{d}\zeta}
    =-\frac{\partial H}{\partial\theta},
    \label{eq:HamiltonP}
\end{equation}

and

\begin{equation}
    \frac{\mathrm{d}\theta}{\mathrm{d}\zeta}
    =\frac{\partial H}{\partial P}.
    \label{eq:HamiltonTheta}
\end{equation}

Thus, $\theta$ and $P$ constitute a pair of
canonically conjugate variables, with $\zeta$
playing the role of the evolution parameter.
Substituting the expression for the normalized
vector potential into Eq.~\eqref{eq:H_from_a},
we finally obtain

\begin{equation}
    H(P,\theta)=
    \frac{1}{2}(P-1)^2
    +2\epsilon\sqrt{P}\cos\theta.
    \label{eq:dimensionless_H}
\end{equation}

It is worth emphasizing that this Hamiltonian
does not represent the mechanical energy of a
particle, but rather a function related to the
magnetic flux that governs the spatial geometry
of magnetic field lines.

Since the Hamiltonian has no explicit dependence on
$\zeta$, it is conserved along magnetic field lines,
which therefore lie on invariant curves defined by
$H(P,\theta)=H_0$, where $H_0$ is a constant.
These curves represent the transverse cross sections
of magnetic surfaces, and the conservation of $H$
ensures the integrability of this autonomous
Hamiltonian system with one degree of freedom.
Furthermore, according to Liouville's theorem,
the canonical formulation guarantees the preservation
of the phase-space area element
$\mathrm{d}P\,\mathrm{d}\theta$ along the field-line
evolution.

\section{Evolution of the Phase-Space Structure}
\label{sec:phase_evolution}

The Hamiltonian formulation developed in the preceding
section allows us to investigate how the topology of
magnetic field lines changes with the dimensionless
transverse field strength $\epsilon$. Of particular
interest are the formation and growth of the magnetic
island, the evolution of the fixed-point structure,
and the eventual disappearance of the separatrix.

For weak transverse fields, $\epsilon\ll 1$, the
Hamiltonian can be approximated near the unperturbed
surface $P=1$. Introducing $u=P-1$ and retaining
the leading-order contributions, we obtain

\begin{equation}
    H(u,\theta)\simeq
    \frac{u^2}{2}+2\epsilon\cos\theta.
    \label{eq:H_approx}
\end{equation}

This approximation allows us to estimate the
width of the magnetic island. The separatrix
passes through $(u,\theta)=(0,0)$, where
$H_{\mathrm{sep}}=2\epsilon$. Its maximum
excursion in $u$ occurs at $\theta=\pi$,
yielding

\begin{equation}
    u_{\max}=2\sqrt{2\epsilon}.
\end{equation}

Since $P=1+u$, the maximum value of the
canonical radial coordinate is
$P_{\max}=1+2\sqrt{2\epsilon}$.
The approximate Hamiltonian is symmetric
about $P=1$, so the full island width is

\begin{equation}
    \Delta P=2(P_{\max}-1)
    =4\sqrt{2\epsilon}.
    \label{eq:island_width}
\end{equation}

Thus, the island width grows with the square
root of the transverse field strength. The
resulting scaling $u=O(\sqrt{\epsilon})$
also confirms that the terms neglected in
the approximate Hamiltonian are of higher order. The approximation is valid for weak
perturbations, whereas the exact Hamiltonian
must be considered for larger values of $\epsilon$.

\begin{figure}[htbp]
    \centering
    \includegraphics[width=\linewidth]{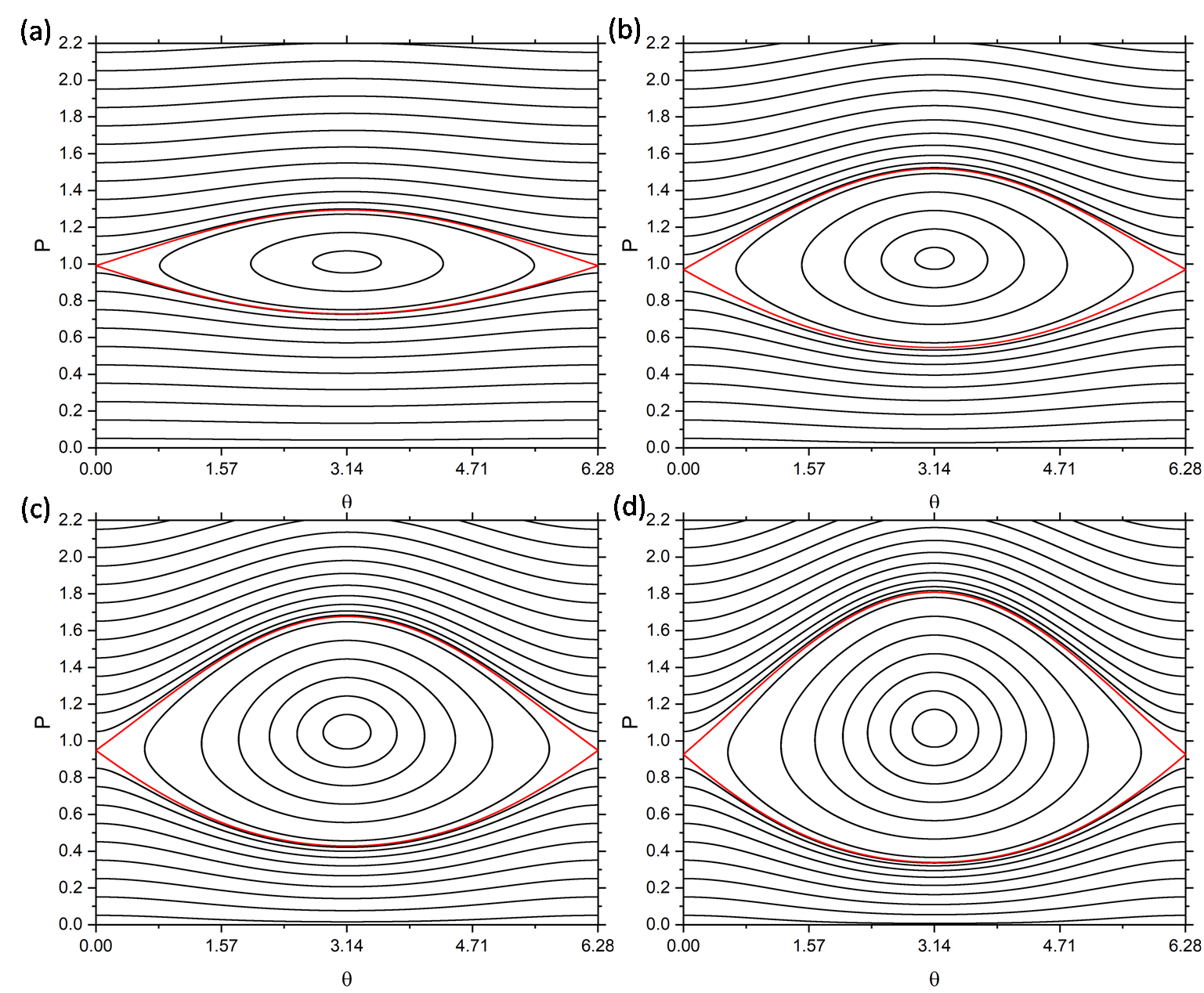}
    \caption{Canonical phase portraits in the
    $(\theta,P)$ plane for increasing transverse field
    strengths: (a) $\epsilon=0.01$,
    (b) $\epsilon=0.03$, (c) $\epsilon=0.05$, and
    (d) $\epsilon=0.07$. The red curves indicate
    the separatrices bounding the magnetic islands,
    while the black curves represent invariant
    Hamiltonian trajectories.}
    \label{fig:islandgrowth}
\end{figure}

The growth of the magnetic island is illustrated in
Fig.~\ref{fig:islandgrowth}, which presents the phase-space
structure for four increasing values of $\epsilon$.
The red curves (color online) represent the separatrices, while the
black curves correspond to other invariant Hamiltonian
trajectories. As the transverse field strength increases,
the separatrix expands in the canonical coordinate $P$,
enclosing a progressively larger region around the
elliptic fixed point. This behavior is consistent with
the square-root scaling derived above, while the
deformation of the surrounding invariant curves reflects
the nonlinear structure of the exact Hamiltonian.

As the transverse field strength increases further,
the inner elliptic and hyperbolic fixed points
identified in Sec.~2 approach one another. Both
are located at $\theta=0$. Since a fixed point
requires $\mathrm{d}\theta/\mathrm{d}\zeta
=\partial H/\partial P=0$, their canonical
coordinates satisfy

\begin{equation}
    \epsilon=\sqrt{P_*}(1-P_*),
    \qquad
    P_*\in\{P_{\mathrm{in}},P_{\mathrm H}\}.
    \label{eq:bifurcation_condition}
\end{equation}

\begin{figure}[htbp]
    \centering
    \includegraphics[width=0.8\linewidth]{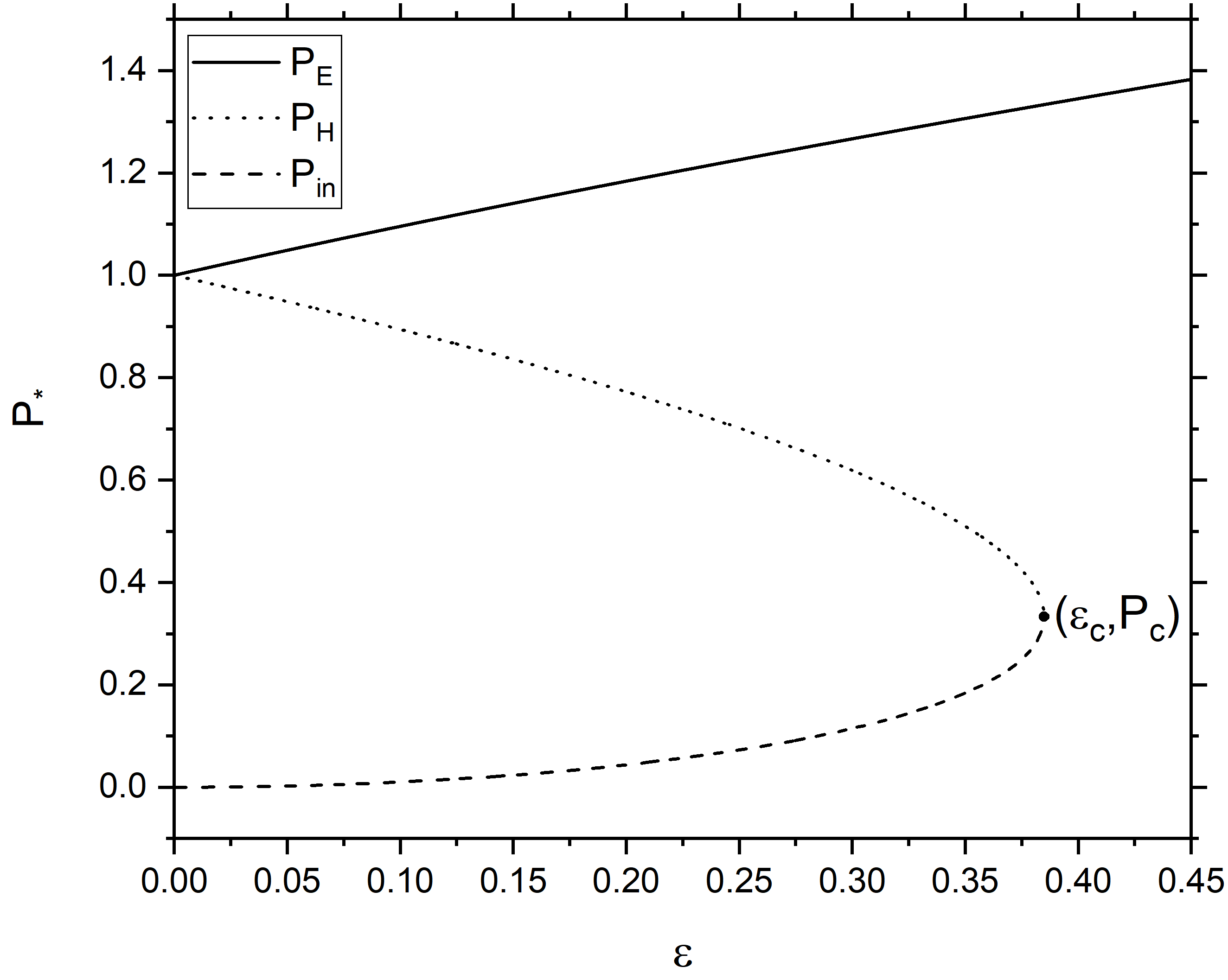}
    \caption{Bifurcation diagram showing the canonical
coordinates of the fixed points as functions of
the transverse field strength $\epsilon$.
The dashed and dotted curves correspond to the
inner elliptic ($P_{\mathrm{in}}$) and hyperbolic
($P_{\mathrm H}$) fixed points, respectively,
while the solid curve represents the outer
elliptic point ($P_{\mathrm E}$).
The saddle--centre bifurcation occurs at
$\epsilon_c=2/(3\sqrt{3})$, where
$P_{\mathrm{in}}=P_{\mathrm H}=1/3$.
The endpoints at $\epsilon=0$ represent
the limits of the corresponding branches.}
    \label{fig:bifurcation}
\end{figure}

For sufficiently small $\epsilon$, this equation
admits two positive solutions,
$P_{\mathrm{in}}\simeq\epsilon^2$ and
$P_{\mathrm H}\simeq1-\epsilon$.
As $\epsilon$ increases, these solutions
approach each other and eventually coalesce
at the maximum of $\epsilon(P)$, where
$\mathrm{d}\epsilon/\mathrm{d}P=0$.
This condition yields the critical values

\begin{equation}
    P_c=\frac{1}{3},
    \qquad
    \epsilon_c=\frac{2}{3\sqrt{3}}
    \approx0.3849.
    \label{eq:critical}
\end{equation}
At $\epsilon=\epsilon_c$, the inner elliptic
and hyperbolic fixed points merge in a
saddle--centre bifurcation and disappear
for $\epsilon>\epsilon_c$, while the outer
elliptic fixed point $P_{\mathrm E}$ located at $\theta=\pi$ persists.
This evolution is illustrated in
Fig.~\ref{fig:bifurcation}. At $\epsilon=0$,
the branches $P_{\mathrm H}$ and $P_{\mathrm E}$
both approach $P=1$, corresponding to the
degenerate circle of stationary field lines
of the axisymmetric configuration rather
than two isolated fixed points. Meanwhile,
$P_{\mathrm{in}}\to0$, where the polar
coordinate $\theta$ becomes undefined.

\begin{figure}[htbp]
    \centering
    \includegraphics[width=\linewidth]{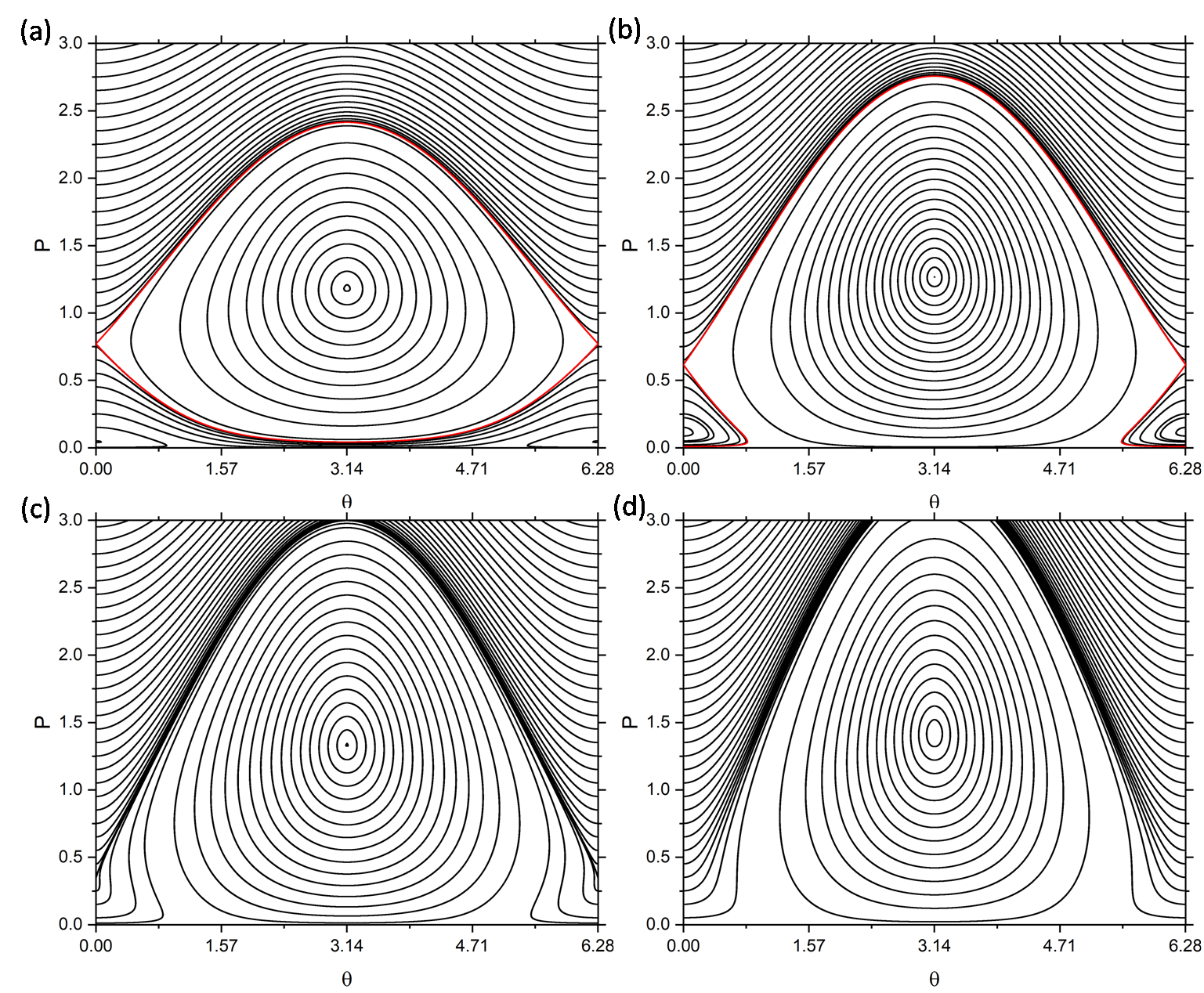}
    \caption{Canonical phase portraits in the
    $(\theta,P)$ plane for increasing transverse field
    strengths: (a) $\epsilon=0.2$,
    (b) $\epsilon=0.3$, (c) $\epsilon=\epsilon_c$, and
    (d) $\epsilon=0.5$. The red curves
(color online) indicate the separatrices
present in panels (a) and (b), while the
black curves represent invariant Hamiltonian
trajectories. The inner elliptic and
hyperbolic fixed points coalesce at
$\epsilon_c$, leading to the disappearance
of the separatrix for $\epsilon>\epsilon_c$.}
    \label{fig:disapearsep}
\end{figure}

The evolution of the phase-space structure across the
saddle--centre bifurcation is illustrated in
Fig.~\ref{fig:disapearsep}. As $\epsilon$ increases,
the inner elliptic and hyperbolic fixed points
approach each other, while the separatrix undergoes
a progressive deformation. An additional geometrical
transition occurs when the Hamiltonian at the
hyperbolic point satisfies $H_{\mathrm H}=1/2$,
which is also the value of $H$ at $P=0$.
Combining this condition with
$\epsilon=\sqrt{P_{\mathrm H}}(1-P_{\mathrm H})$
yields $P_{\mathrm H}=2/3$ and
$\epsilon_t=2/(3\sqrt{6})\approx0.2722$.
At this value, the separatrix reaches the cylinder
axis, where the polar angle $\theta$ becomes
undefined. Consequently, the eye-shaped separatrix
observed at $\epsilon=0.2$ develops two side
lobes in the $(\theta,P)$ representation at
$\epsilon=0.3$. This change reflects the
singularity of polar coordinates at the cylinder
axis rather than a new bifurcation of fixed points.
At $\epsilon=\epsilon_c$, the inner elliptic and
hyperbolic points coalesce, and for
$\epsilon>\epsilon_c$ the associated separatrix
disappears. Nevertheless, the distinction between
librational and rotational trajectories persists,
now determined by whether the corresponding
magnetic surfaces enclose the cylinder axis.
The boundary between these two families is
associated with the Hamiltonian level $H=1/2$,
which passes through $P=0$, rather than with
a hyperbolic separatrix.

\begin{figure}[htbp]
    \centering
    \includegraphics[width=\linewidth]{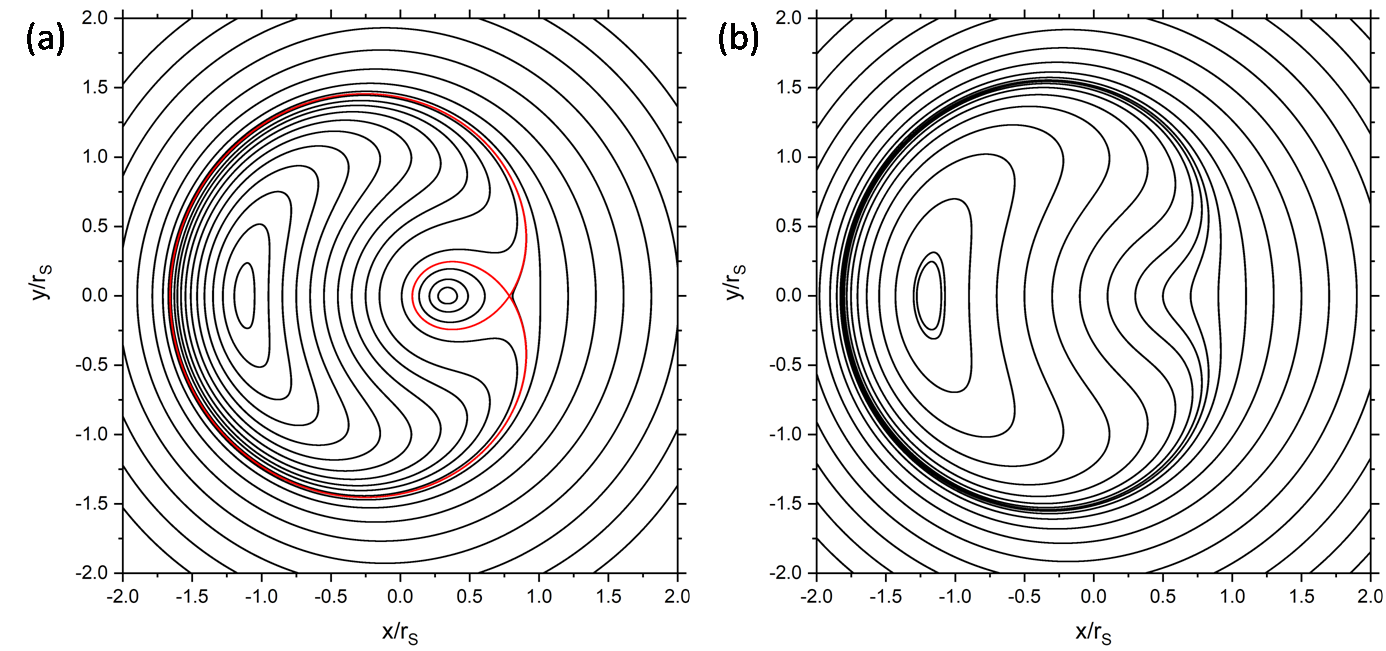}
    \caption{Transverse magnetic surfaces in the
    Cartesian plane before and after the
    saddle--centre bifurcation:
    (a) $\epsilon=0.3<\epsilon_c$, showing the
    two lobes of the separatrix highlighted
    in red (color online);
    (b) $\epsilon=0.5>\epsilon_c$, showing
    the invariant curves surrounding the
    remaining elliptic fixed point after
    the disappearance of the separatrix.}
    \label{fig:cartesianbifurcation}
\end{figure}

The geometrical consequences of the saddle--centre
bifurcation are further illustrated in
Fig.~\ref{fig:cartesianbifurcation}, which compares
magnetic surfaces in the transverse Cartesian plane
for $\epsilon=0.3$ and $\epsilon=0.5$.
Before the bifurcation, the separatrix consists
of two lobes meeting at the hyperbolic fixed point,
each enclosing an elliptic fixed point.
After the bifurcation, the inner elliptic and
hyperbolic fixed points disappear, together with
the separatrix. The remaining magnetic surfaces
form smooth closed curves surrounding the outer
elliptic fixed point. The apparent crowding of invariant curves in
panel (b) reflects the choice of initial conditions
uniformly spaced in radius along the positive
$x$ axis. Thus, the bifurcation
reorganizes the topology of the magnetic surfaces
without destroying the integrability of the system.

\FloatBarrier
\section{Pedagogical Perspective}

The model developed here provides a connection
between electromagnetism and Hamiltonian mechanics
within a unified physical example. In an
undergraduate electromagnetism course, the
prescribed current distribution offers a starting
point for applying Ampère's law and examining
how the radial dependence of the magnetic field
determines the geometry of its field lines.
In analytical mechanics, the same configuration
provides a nonmechanical application of Hamilton's
equations, in which the evolution parameter is
a spatial coordinate rather than time. The model can therefore be introduced as an
extension of the standard applications of
Ampère's law and revisited in analytical
mechanics courses when discussing fixed-point
stability and phase-space topology.

In conventional undergraduate treatments,
applications of Ampère's law generally rely
on highly symmetric configurations, for which
the magnetic field is constant along an
Amperian loop or along selected portions of it,
as in the ideal solenoid. Determining magnetic
fields in less symmetric configurations often
requires more elaborate mathematical methods.
The present model offers an alternative approach:
an azimuthal field obtained from Ampère's law
is superposed with uniform axial and transverse
fields. Although each contribution is simple,
the resulting non-axisymmetric configuration
exhibits a much richer field-line geometry
than the familiar circular or helical trajectories.
Within this analytically tractable model,
students can explore the reversal of the
winding direction, the emergence of elliptic
and hyperbolic fixed points, the formation of
magnetic islands and separatrices, and their
subsequent evolution through a saddle--centre
bifurcation.

A further educational feature is that these
nontrivial structures arise in an exactly
integrable system. This allows students to
distinguish the existence of separatrices
and bifurcations from the onset of chaotic
dynamics. Moreover, comparing magnetic surfaces
in Cartesian coordinates with canonical phase
portraits provides an opportunity to examine
the role of coordinates in the representation
of dynamical systems. In particular, the
geometrical transformation of the separatrix
when it reaches the cylinder axis can be
contrasted with the saddle--centre bifurcation,
which involves the actual collision and
disappearance of fixed points. These features
make the model accessible to advanced
undergraduate students without requiring
specialized knowledge of plasma physics.

\section{Conclusions}\label{sec:conclusions}

We have presented a magnetostatic example in which elementary
electromagnetic calculations lead systematically to Hamiltonian
mechanics. A prescribed current profile, treated through Amp\`ere's
law, generates an azimuthal field whose sign reverses at a radius
different from the reversal radius of the local current density.
The associated axisymmetric field lines wind in opposite senses
on either side of the surface where their spatial angular rotation
vanishes.

Adding a static transverse field breaks the axial symmetry but does
not destroy integrability. The vector potential supplies a natural
field-line Hamiltonian after a suitable choice of canonical variables. The exact autonomous Hamiltonian
then allows an analytical classification of elliptic and
hyperbolic fixed points, identifies their separatrix, and predicts
a saddle--centre collision at $\epsilon_c=2/(3\sqrt3)$.
Near the unperturbed zero-rotation surface, an
approximation explains the square-root dependence of the magnetic
island width on the transverse field.

The fundamental pedagogical message is that Hamiltonian trajectories
need not represent particles moving in time. Here they are the
spatial coordinates of magnetic field lines as functions of the
axial position. This example provides a concrete connection
between vector calculus, magnetic fields, canonical variables,
phase portraits and nonlinear bifurcations, without requiring a
solution of the full plasma equilibrium equations or any appeal to
chaotic field-line motion.

An important feature of the present model is that the breaking of cylindrical symmetry produces magnetic islands and separatrices without destroying integrability. This property follows from the absence of explicit axial dependence in the Hamiltonian. Introducing a periodic variation of the transverse magnetic field along the axial direction would lead to a nonautonomous Hamiltonian system, in which the separatrix may break up and chaotic field-line trajectories may emerge. Despite the loss of integrability, the canonical formulation would still ensure phase-space area preservation. Such an extension provides a natural connection between the integrable dynamics examined here and the broader study of Hamiltonian chaos in magnetic field-line systems.

\end{document}